%% file: arxiv_main.tex
\documentclass[conference]{IEEEtran}
\IEEEoverridecommandlockouts

\usepackage{graphicx}
\graphicspath{{./figs/}}

\usepackage{subcaption}
\usepackage{amsmath, amssymb}
\usepackage{mathtools}

\usepackage{enumitem}
\setlist[description]{nosep,style=multiline, labelindent=2mm, leftmargin=12mm}

\usepackage[acronym]{glossaries} 
\loadglsentries[acronym]{acronyms}

\allowdisplaybreaks

\newcommand\copyrighttext{%
   This work has been submitted to the IEEE for possible publication. \\
   Copyright may be transferred without notice, after which this version may no longer be accessible.
 }

\begin{document}

\title{ISAC Beampattern Design and Performance Tradeoffs Under Different Propagation Conditions}

\author{
    \IEEEauthorblockN{
        Kenan~Turbic\IEEEauthorrefmark{1},
        Berkan~Kilic\IEEEauthorrefmark{1},
        S\l{}awomir Sta\'nczak\IEEEauthorrefmark{1}\IEEEauthorrefmark{2}
        }%
	\IEEEauthorblockA{\IEEEauthorrefmark{1}
            Fraunhofer Heinrich Hertz Institute (HHI),
            Berlin, Germany \\
        }%
        \IEEEauthorblockA{\IEEEauthorrefmark{2}
            Technische Universit{\"a}t Berlin, Germany
        }%
        \IEEEauthorblockA{
            kenan.turbic@hhi.fraunhofer.de
        }%
        \thanks{This work was supported by the Federal Ministry of Research, Technology and Space (BMFTR, Germany) in the “Souverän. Digital. Vernetzt.” programme, joint projects xG-RIC (grant numbers: 16KIS2429K and 16KIS2434) and SENSATION (grant number: 16KIS2526).}
}

\IEEEpubid{%
  \begin{minipage}[t]{0.8\textwidth}\vspace{7mm} \centering
      \footnotesize \copyrighttext
  \end{minipage}
}
\makeatletter
\def\@IEEEpubidpullup{0pt}
\makeatother

\maketitle

\begin{abstract}
Beampattern design for optimal spatial power distribution and efficient receiver-side processing is one of the key aspects of array processing in multi-antenna communication, radar, and emerging \gls{isac} systems.
This paper considers \gls{isac} beamforming design based on a matrix nearness approach, optimizing the transmit covariance matrix to approximate a desired sensing beampattern while satisfying communication constraints.
We investigate the resulting beamforming characteristics and sensing-communication tradeoffs under different user propagation conditions, including \gls{los} and non-\gls{los} scenarios with distributed and concentrated scattering.
The results reveal the underlying power tradeoff between sensing and communication, as well as between different propagation paths.
\end{abstract}


\glsresetall 

\section{Introduction}
\label{sec:intro}

\Gls{isac} enables radar sensing and wireless communication to share hardware and spectrum through dual-functional waveform and precoder design \cite{sturm2011waveform}.
An \gls{isac} has two main objectives, i.e., to illuminate the sensing directions with sufficient power to produce strong target echoes that can be detected with high probability, and to ensure that the \gls{snr} experienced by the communication users is sufficiently high to maintain the required link quality.

In multi-antenna systems, these objectives can be addressed by optimizing the \gls{tx} beampattern through the design of the signal covariance matrix \cite{stoica2007probing, li2008mimo}.
A common approach matches the beampattern to a given template design, concentrating power in the sensing directions \cite{fuhrmann2008transmit} and suppressing the cross-correlation between signals for improved \gls{rx} processing \cite{stoica2007probing}, subject to communication \gls{qos} constraints \cite{liu2020joint, hua2023optimal}.

The conventional approach formulates the beampattern design problem as a quadratic semidefinite program, typically solved via general-purpose interior-point solvers that result in prohibitive computational complexity for massive \gls{mimo} arrays.
The recently proposed matrix nearness formulation \cite{kilic_letter, kilic_jsac} avoids this complexity and admits efficient first-order solution methods.
Moreover, defining the \gls{qos} constraints with statistical \gls{csi} further enables long-term beamforming, avoiding frequent channel estimation and feedback \cite{bengtsson2018optimum, lozano2007long}.

In these frameworks, the sensing-communication tradeoff is controlled only implicitly, through a weighting parameter or the \gls{qos} thresholds.
However, the \gls{qos} constraints depend on the propagation conditions, and so does the resulting tradeoff.
A clear understanding of this dependence can help identify ways to simplify the beamforming algorithms.

In this paper, we extend the matrix nearness framework \cite{kilic_letter} by formulating the communication \gls{qos} constraints in terms of the long-term channel statistics.
Using a general Rician channel model with non-uniform scattering, modeled via the von Mises distribution \cite{Abdi2002}, we investigate how the propagation conditions affect the beampattern design and the sensing-communication tradeoff.
The results show that the tradeoff manifests primarily in the distribution of the \gls{tx} power between the two objectives.

The remainder of the paper is organized as follows.
Section~\ref{sec:system_model} introduces the \gls{isac} system model, and Section~\ref{sec:channel_model} presents the Rician channel model with von Mises scattering.
Section~\ref{sec:opt_frmwrk} formulates the covariance matrix design problem, Section~\ref{sec:results} presents the numerical results and tradeoff analysis, while the concluding remarks are given in Section~\ref{sec:conclusions}.

\section{System Model}
\label{sec:system_model}

We consider an \gls{isac} \gls{bs} that uses a single waveform for radar illumination and for wireless communication with \(K_C<M_T\) users.
The \gls{bs} employs a \gls{ula} with \(M_T\) elements and half-wavelength spacing and operates in the far field.
Each communication user is assumed to have \(M_R\) antennas.
We assume propagation in the horizontal plane, neglecting the vertical aspect.

For sensing, the target illumination intensity is determined by the \gls{tx} beampattern \cite{stoica2007probing}, characterizing the spatial distribution of the radiated power.
The beampattern depends on the signal covariance matrix and is given by \cite{li2008mimo}
\begin{align}
	P(\phi)
	&= \mathbb{E}\!\left\{\left|\boldsymbol{a}_{T}^{H}(\phi)\,\boldsymbol{x}\right|^2\right\} \notag \\
	&= \boldsymbol{a}_{T}^{H}(\phi)\,\boldsymbol{R}_x\,\boldsymbol{a}_{T}(\phi),
	\label{eq:beampattern_tx}
\end{align}
where
\begin{description}
    \item[$\phi$] azimuth \gls{aod};
    \item[$\boldsymbol{a}_T$] \gls{tx} antenna array steering vector;
    \item[$\boldsymbol{R}_x$] \gls{tx} signal covariance matrix, i.e.,
    \begin{align}
		\boldsymbol{R}_x \coloneqq \mathbb{E}\!\left\{\boldsymbol{x}[n]\boldsymbol{x}^{H}[n]\right\};
	\end{align}
    \item[$\boldsymbol{x}$] baseband \gls{tx} signal vector, i.e., $\boldsymbol{x}\in\mathbb{C}^{M_T}$;
    \item[$(\,.\,)^H$] matrix Hermitian transpose operator;
    \item[$\mathbb{E}\{\,.\,\}$] statistical expectation.
\end{description}
For the half-wavelength \gls{ula}, the steering vector is
\begin{equation}
	\boldsymbol{a}_{T}(\phi)
	\triangleq
	\big[1,\; e^{j\pi\sin\phi},\; \ldots,\; e^{j(M_T-1)\pi\sin\phi}\big]^{T}.
	\label{Eqn:SteeringVector}
\end{equation}
The \gls{rx} array steering vector \(\boldsymbol{a}_{R}(\phi)\) is defined in the same way, with \(M_R\) in place of \(M_T\).

For communication users ($i=1,\ldots,K_C$), the \gls{rx} signal for the $n$-th symbol transmission can be expressed as \cite{tse2005fundamentals}
\begin{equation}
	\boldsymbol{y}_{i}[n]
	=
	\boldsymbol{H}_{i}\boldsymbol{x}[n]+\boldsymbol{w}_{i}[n],
	\label{Eqn:SingleUser}
\end{equation}
where
\begin{description}
    \item[$\boldsymbol{H}_{i}$] channel matrix, i.e., $\boldsymbol{H}_{i}\in\mathbb{C}^{M_R\times M_T}$;
    \item[$\boldsymbol{w}_{i}$] white Gaussian noise, i.e., $\boldsymbol{w}_{i}[n]\sim\mathcal{CN}(\boldsymbol{0},\sigma_i^{2}\boldsymbol{I}_{M_R})$;
    \item[$\boldsymbol{I}_{M}$] identity matrix ($M \times M$);
    \item[$\sigma_i^{2}$] noise variance.
\end{description}
Users are assumed to observe independent noise realizations.

An important channel characteristic is given by
\begin{align}
	\boldsymbol{\bar{\Omega}}_i
	&= \mathbb{E}\{ \boldsymbol{H}_{i}^{H}\boldsymbol{H}_{i} \},
	\label{eq:omega}
\end{align}
where
\begin{description}
    \item[$\mathbb{E}\{\,.\,\}$] statistical expectation.
\end{description}
It corresponds to the spatial correlation matrix associated with the \gls{tx}-side scattering, representing a slowly changing channel statistic.
Moreover, it determines the average \gls{snr} experienced by the $i$-th user \cite{kilic_letter}, i.e.,
\begin{equation}
	\bar{\Gamma}_i
	=
	\frac{\mathrm{Tr}(\bar{\boldsymbol{\Omega}}_{i}\boldsymbol{R}_x)}{\sigma_i^{2} M_R}.
	\label{eq:snr}
\end{equation}
This expression shows that the \gls{tx} signal covariance matrix also determines the communication link quality in addition to shaping the spatial \gls{tx} power distribution for sensing, and both objectives can be embedded in its design.

\section{Channel Model}
\label{sec:channel_model}
Assuming a Rician channel, with the presence of a dominant \gls{los} component in addition to the scattered one, the channel matrix for the $i$-th user can be modeled as \cite{tse2005fundamentals}
\begin{equation}
	\boldsymbol{H}_{i}
	= \sqrt{\beta_i} \left( \sqrt{\frac{K_i}{K_i+1}} \boldsymbol{H}_{LoS,i} + \sqrt{\frac{1}{K_i+1}} \boldsymbol{H}_{sc,i} \right),
	\label{eq:ch_model}
\end{equation}
where
\begin{description}[leftmargin=14mm]
    \item[$\beta_i$] large-scale fading coefficient, i.e., $\beta_i>0$;
    \item[$K_i$] Rician $K$-factor, i.e., $K_i \ge 0$;
    \item[$\boldsymbol{H}_{LoS, i}$] \gls{los} component, i.e., $\boldsymbol{H}_{LoS, i}\in\mathbb{C}^{M_R\times M_T}$;
    \item[$\boldsymbol{H}_{sc, i}$] scattered component, i.e., $\boldsymbol{H}_{sc, i}\in\mathbb{C}^{M_R\times M_T}$.
\end{description}
The component matrices $\boldsymbol{H}_{LoS,i}$ and $\boldsymbol{H}_{sc,i}$ in \eqref{eq:ch_model} are normalized to unit power gain, while $\beta_i$ determines the local average \gls{rx} signal power.

The \gls{los} component can be expressed as
\begin{equation}
	\boldsymbol{H}_{LoS,i}
	= e^{j\varphi_i} \boldsymbol{a}_{R}(\phi_{R, i}^{LoS})\boldsymbol{a}_{T}^{H}(\phi_{T, i}^{LoS}),
	\label{Eqn:ch_los}
\end{equation}
where
\begin{description}
    \item[$\varphi_i$] \gls{los} component's phase, i.e., $\varphi_i\sim\mathcal{U}[0,2\pi]$;
    \item[$\phi_{T/R, i}^{LoS}$] \gls{los} component's \gls{aod}/\gls{aoa}.
\end{description}
It should be pointed out that the phase $\varphi_i$ cancels out in \eqref{eq:omega}, having no effect on the \gls{snr} in \eqref{eq:snr}.

The scattered component is a result of a phasor sum of a multitude of random multipath components, hence being zero-mean Gaussian distributed.
Its spatial correlation is determined by the angular distribution of scatterers around the \gls{tx}/\gls{rx}.
In this work, we adopt the von Mises distribution of scatterers \cite{Abdi2002}, with the corresponding angular \gls{pdf} given by \cite{Abdi2002}
\begin{equation}
	p_\phi(\phi; \mu_i, \kappa_i)
	= \frac{\exp\!\big(\kappa_i\cos(\phi-\mu_i)\big)}{2\pi I_0(\kappa_i)}, \quad \phi\in[-\pi,\pi),
	\label{Eqn:VonMises}
\end{equation}
where
\begin{description}
    \item[$\mu_i$] mean \gls{aod}/\gls{aoa};
    \item[$\kappa_i$] concentration parameter;
    \item[$I_0(\,.\,)$] modified Bessel function (first kind, zeroth order).
\end{description}
The mean \gls{aod}/\gls{aoa} specifies the mean scattering direction, while the concentration parameter determines the spread of scatterers around this mean.
This scattering model is widely used due to its good agreement with measurements \cite{Abdi2002} and its modeling flexibility, including uniform scattering ($\kappa_i=0$) and single-direction scattering ($\kappa_i \rightarrow\infty$) as special cases.
Moreover, a mixture of von Mises distributions can be used to approximate an arbitrary angular scattering distribution.

For simulation purposes, by assuming independent scattering at the \gls{tx} and \gls{rx} (i.e., \glspl{aod} and \gls{aoa} are independent), the scattered component can be represented by the Kronecker model \cite[Eq. 20]{almers2007survey}, i.e.,
\begin{equation}
	\boldsymbol{H}_{\mathrm{sc},i}
	=
	\boldsymbol{R}_{R,i}^{1/2}\,
	\boldsymbol{W}_{i}\,
	\boldsymbol{R}_{T,i}^{1/2},
	\label{Eqn:KroneckerScattering}
\end{equation}
where
\begin{description}[leftmargin=14mm]
    \item[$\boldsymbol{W}_{i}$] white noise matrix, i.e., $[\boldsymbol{W}_{i}]_{mn} \sim \mathcal{CN}(0,1)$;
    \item[$\boldsymbol{R}_{T/R,i}$] spatial correlation matrix due to \gls{tx}/\gls{rx} scattering;
    \item[$(\,.\,)^{1/2}$] square root of a matrix.
\end{description}

The \gls{tx}/\gls{rx} correlation matrices shape the correlation of the columns/rows of $\boldsymbol{H}_{\mathrm{sc},i}$.
Their elements correspond to the correlation coefficients between signals at the array elements.
For the von Mises scattering model, these are given by%
\footnote{
	Without loss of generality, we assume $\mu_i$ to be given relative to the array broadside direction.
	The indices T/R are dropped for conciseness.
}
\begin{equation}
	\begin{aligned}
		[\boldsymbol{R}_{i}]_{mn}
		&= \frac{I_0\!\left( \sqrt{\kappa_i^{2}-\pi^{2}(m-n)^{2} +j 2\pi\kappa_i(m-n)\sin\mu_i}\right)}{I_0(\kappa_i)}.
	\end{aligned}
	\label{Eqn:VmCorrelation}
\end{equation}
Therefore, the channel correlation matrix depends on the mean direction, or alternatively the array orientation, and the concentration of scattering at the \gls{tx} and \gls{rx} sides.
For $\kappa_i=0$ (uniform scattering), \eqref{Eqn:VmCorrelation} reduces to
\begin{align}
	[\boldsymbol{R}_{i}]_{mn} = J_0(\pi|m-n|).
\end{align}
In this case, the correlation depends only on the relative separation between antenna elements.

It is important to point out that this special case results in a lower correlation between antenna elements, but not in a spatially white channel matrix, i.e., $\boldsymbol{H}_{\mathrm{sc},i}$ with \gls{iid} $\mathcal{CN}(0,1)$ elements.
The latter case, being widely adopted in the literature, corresponds to the 3D isotropic scattering case \cite{Turbic2024corr}.

Note that the parameters $(K_i,\kappa_i,\mu_i)$ determine the propagation regime the user is experiencing.
For $K_i \to \infty$, only the \gls{los} component is present.
For $K_i=0$, the \gls{los} component disappears, leaving only the scattered component.
Large $\kappa_i$ concentrates the scattered power close to $\mu_i$, and the limiting case of $\kappa_i\to\infty$ results in a single-direction scattering channel similar to the \gls{los}-only case.

Finally, note that substituting \eqref{eq:ch_model} into \eqref{eq:omega}, while additionally acknowledging that $\mathbb{E}\{\boldsymbol{W}_{i}\}=\boldsymbol{0}$ and $\mathrm{Tr}(\boldsymbol{R}_{R,i})=M_R$, yields
\begin{align}
	\boldsymbol{\bar{\Omega}}_i
	&= \beta_i M_R
	\left(
	\frac{K_i}{K_i+1}\, \boldsymbol{a}_{T}(\phi_{T, i}^{LoS})\boldsymbol{a}_{T}^{H}(\phi_{T, i}^{LoS})
	+
	\frac{1}{K_i+1} \boldsymbol{R}_{T,i}
	\right).
	\label{eq:omega_vm}
\end{align}
We observe that, under the assumed Kronecker scattering model with normalized \gls{rx} and \gls{tx} correlation matrices, $\boldsymbol{\bar{\Omega}}_i$ depends on the \gls{tx}-side scattering statistics through $\boldsymbol{R}_{T,i}$, characterized by the mean \gls{aod} $\mu_T$ and the corresponding concentration parameter $\kappa_T$.
The \gls{rx}-side spatial correlation enters only through $\mathrm{Tr}(\boldsymbol{R}_{R,i})=M_R$.
Therefore, the \gls{rx} scattering distribution has no effect on the \gls{snr} in \eqref{eq:snr}.

\section{Beampattern Design Framework}
\label{sec:opt_frmwrk}

The \gls{isac} beampattern design based on the matrix nearness approach can be formulated as \cite{kilic_letter}
\begin{subequations}
	\begin{align}
		\min_{\boldsymbol{R}_x}\quad
		&\big\|\boldsymbol{R}_x- \eta\boldsymbol{D}\boldsymbol{T}\boldsymbol{D}^H \big\|_F^2
		\label{eq:cvx_opt_cost}
		\\
		\mathrm{s.t.}\quad
		& \mathrm{Tr}(\bar{\boldsymbol{\Omega}}_i\boldsymbol{R}_x)\ge\Gamma_i,  &&  i = 1, \ldots, K_C
		\label{eq:cvx_opt_cnstr_snr}
		\\
		& [\boldsymbol{R}_x]_{mm}=P_T/M_T,  &&   m = 1, \ldots, M_T
		\label{eq:cvx_opt_cnstr_pow}
		\\
		& \boldsymbol{R}_x \succeq \boldsymbol{0},
		\label{eq:cvx_opt_cnstr_semidef}
	\end{align}
	\label{eq:cvx_opt}
\end{subequations}
where
\begin{description}
	\item[$\boldsymbol{D}$] steering matrix for a discrete angular grid;
	\item[$\boldsymbol{T}$] target beampattern design template matrix;
    \item[$\eta$] power normalization constant;
    \item[$\Gamma_i$] minimum user \gls{snr} threshold, i.e., $\Gamma_i = \bar{\Gamma}_i\sigma_i^2 M_R$;
    \item[$P_T$] total available \gls{tx} power;
    \item[$K_C$] number of communication users;
    \item[$\big\|\,.\,\big\|_F$] Frobenius norm;
    \item[$\mathrm{Tr}(\,.\,)$] matrix trace.
\end{description}

The steering matrix for a discrete \gls{aod} grid is given as \cite{heath2016overview}
\begin{equation}
	\boldsymbol{D}
	=
	\frac{1}{\sqrt{N_\phi}}
	\big[
		\boldsymbol{a}_T(\bar{\phi}_1),\;
		\ldots,\;
		\boldsymbol{a}_T(\bar{\phi}_{N_\phi})
	\big],
	\label{eq:steering_mat}
\end{equation}
where
\begin{description}
    \item[$\bar{\phi}_i$] angular grid points, with $i = 1, \ldots, N_\phi$;
    \item[$N_\phi$] angular grid size, assuming $N_\phi \gg M_T$.
\end{description}
The grid samples are taken uniformly in the electrical angle, $\pi\sin\phi$, such that $\boldsymbol{D}\boldsymbol{D}^H=\boldsymbol{I}_{M_T}$ (identity matrix) \cite{globecom_bk}.

The design template matrix specifies the desired properties of $\boldsymbol{R}_x$ for sensing.
Its diagonal elements specify the desired spatial power distribution, $P_d(\bar{\phi}_n)$, on the angular grid, i.e.,
\begin{equation}
	[\boldsymbol{T}]_{nn}
	= P_d(\bar{\phi}_n)
	=
	\begin{cases}
		1, & \bar{\phi}_n \in \Phi_m, \\
		\varepsilon, & \text{otherwise},
	\end{cases},
	n = 1, \ldots, N_\phi,
	\label{eq:template_mat}
\end{equation}
where
\begin{description}
    \item[$\varepsilon$] desired sidelobe level, i.e., $0 \leq \varepsilon \ll 1$;
    \item[$\Phi_m$] subset of directions to be illuminated for sensing.
\end{description}
The off-diagonal elements are zero, to promote low cross-correlation between signals transmitted in different directions.

The power normalization constant is set to
\begin{equation}
\eta
= \frac{P_T}{\mathrm{Tr}(\boldsymbol{D}\boldsymbol{T}\boldsymbol{D}^H)},
\end{equation}
which effectively normalizes the total radiated power to $P_T$.

The optimization constraints in \eqref{eq:cvx_opt} introduce the communication performance objective into the design, and enforce additional properties of $\boldsymbol{R}_x$.
Specifically, the constraints in \eqref{eq:cvx_opt_cnstr_snr} ensure that the minimum required \gls{snr} is met for all communication users.
Without them, \eqref{eq:cvx_opt} reduces to the sensing-only formulation previously presented in \cite{globecom_bk}.
Additionally, \eqref{eq:cvx_opt_cnstr_pow} enforces a uniform distribution of the total power across the \gls{tx} array elements, desirable for the most efficient operation of amplifiers in the analog stage of the \gls{tx} radio frontend, while \eqref{eq:cvx_opt_cnstr_semidef} ensures positive semidefiniteness of $\boldsymbol{R}_x$, i.e., the defining property of covariance matrices.

In summary, the objective \eqref{eq:cvx_opt_cost} shapes the covariance matrix $\boldsymbol{R}_x$ to concentrate the radiated power in a desired angular sector \cite{fuhrmann2008transmit} and to keep the cross-correlation between signals transmitted in different directions low \cite{stoica2007probing, li2008mimo}, while the communication requirements enter as minimum user \gls{snr} constraints \eqref{eq:cvx_opt_cnstr_snr}.
The problem thus yields the Frobenius-norm projection of the reference matrix $\eta\boldsymbol{D}\boldsymbol{T}\boldsymbol{D}^H$ onto the feasible set, defined by \eqref{eq:cvx_opt_cnstr_snr}--\eqref{eq:cvx_opt_cnstr_semidef}.
Being convex, it can be solved efficiently in its dual domain by a projected-gradient method \cite{boyd2005least}, as detailed in \cite{kilic_letter}.

For completeness, we note that, once $\boldsymbol{R}_x$ is obtained, the \gls{tx} waveform to be transmitted from the antennas can be synthesized following the approach in \cite{kilic_jsac}.
A space-time signaling block is constructed whose sample covariance matches $\boldsymbol{R}_x$, so that the designed beampattern and the user \gls{snr} constraints are preserved.
The remaining degrees of freedom are used to embed the communication symbols by minimizing the multi-user interference.
However, unlike the covariance design, the waveform synthesis requires instantaneous \gls{csi} knowledge.

\section{Results Analysis}
\label{sec:results}
In this section, we investigate the impact of communication channel conditions on the optimal \gls{tx} radiation pattern design.
For simplicity and to clearly observe the investigated effects, we consider a scenario with a single contiguous angular sensing region and a single communication user.

The sensing region of interest is centered at $\phi_s = 45^\circ$, with a desired beamwidth of $30^\circ$.
The user's communication channel is assumed to consist of a \gls{los} component and a cluster of multipath components with von Mises-distributed \glspl{aod} and \glspl{aoa}.
The \gls{los} direction toward the user is at $\phi_{\mathrm{LoS}} = 0^\circ$.
The scattering cluster is centered at $\mu_T = -45^\circ$, with different values of the angular concentration parameter $\kappa_T$ being considered.
The \gls{rx}-side scattering (user) is assumed to be uniform, i.e., $\kappa_R = 0$.
Finally, we focus on small-scale fading effects and set the large-scale fading coefficient to $\beta=1$, thereby neglecting the impact of the distance-dependent path loss and shadowing.

\begin{figure}[!t]
	\centering
	\includegraphics[width=0.95\columnwidth]{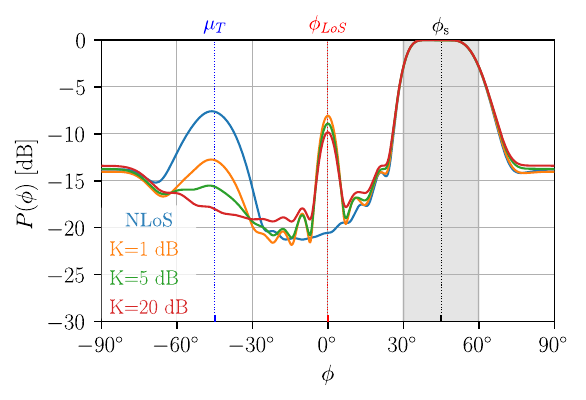}
	\caption{Impact of Rician $K$-factor on the beampattern design (with $\kappa_T = 50$, $\kappa_R = 0$, $\bar{\Gamma}_i$ = 10\,dB).}
	\label{fig:beampattern_vs_k}
\end{figure}

Fig.~\ref{fig:beampattern_vs_k} shows%
\footnote{All beampatterns are normalized to their peak power.}
the impact of the relative \gls{los} component power on the optimal \gls{tx} beampattern.
In the \gls{nlos} case ($K=0$), as expected, no power is transmitted toward the \gls{los} direction, while a distinct sidelobe in the mean scattering direction $\mu_T$ is apparent.
The magnitude of this communication sidelobe is around 8\,dB lower than the sensing mainlobe, which is sufficient to meet the fairly moderate user \gls{snr} requirement of $\bar{\Gamma}_i = 10$\,dB, considered in this case.
With the \gls{los} component present, an additional sidelobe emerges in the \gls{los} direction, taking away an increasing fraction of power from the scattering cluster direction as $K$ increases.
For $K=20$\,dB, the sidelobe at $\mu_T$ disappears and its power is effectively directed toward the \gls{los} direction.

\begin{figure}[!t]
	\centering
	\includegraphics[width=0.95\columnwidth]{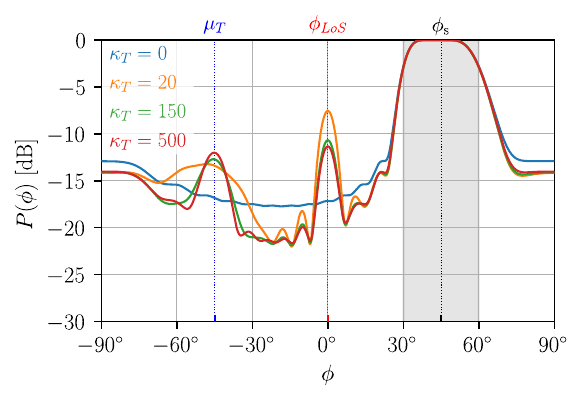}
	\caption{Impact of scattering concentration on the beampattern design (with $K=1$, $\kappa_R = 0$, $\bar{\Gamma}_i$ = 10\,dB).}
	\label{fig:beampattern_vs_kappa}
\end{figure}

Fig.~\ref{fig:beampattern_vs_kappa} shows the \gls{tx} beampatterns obtained for increasingly concentrated scattering, while assuming that an equal amount of power propagates through scattering and the \gls{los} component ($K=1$).
For spatially uniform scattering ($\kappa_T=0$), the beamformer distributes the \gls{tx} power approximately uniformly outside the sensing mainlobe.
As the scattering becomes more concentrated with increasing $\kappa_T$, the sidelobe in the direction of the scattering cluster center emerges and becomes more prominent.
The power appears to be approximately equally divided between the two communication sidelobes.

\begin{figure}[!t]
	\centering
	\includegraphics[width=0.95\columnwidth]{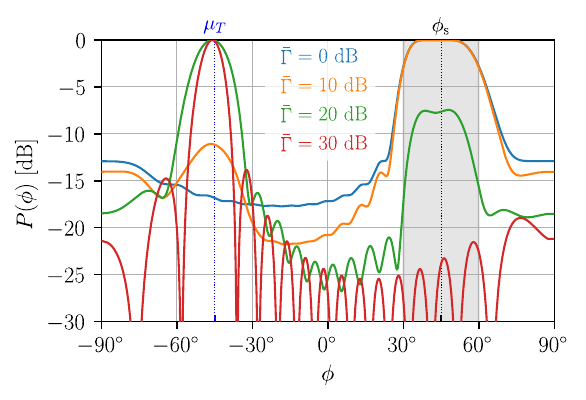}
	\caption{Impact of the minimum user \gls{snr} requirement, $\bar{\Gamma}_i$, on the beampattern design (with $K=0$, $\kappa_T = 50$, $\kappa_R = 0$).}
	\label{fig:beampattern_vs_snr}
\end{figure}

Fig.~\ref{fig:beampattern_vs_snr} shows the effect of the communication \gls{snr} requirement on the designed beampattern, while considering an \gls{nlos} communication channel with concentrated scattering.
For the \gls{snr} requirement of 0\,dB, most of the \gls{tx} power is directed towards the sensing region with the radiation outside of it being low and without distinct peaks.
Increasing the minimum \gls{snr} requirement to 10\,dB results in a distinct communication sidelobe in the direction of the scattering cluster, whereas a 20\,dB requirement evidently shifts the power tradeoff in favor of communication over sensing.
For $30$\,dB communication \gls{snr}, practically all \gls{tx} power is directed toward the communication scattering cluster.

\begin{figure}[!t]
    \centering
    \subfloat[]{
        \includegraphics[width=0.95\columnwidth]{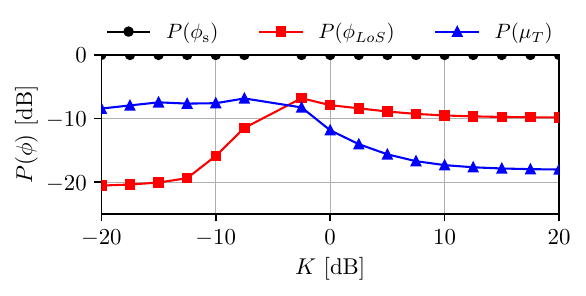}
        \label{fig:pow_vs_k}
		\vspace{-3mm}
    }
    \\
    \subfloat[]{
        \includegraphics[width=0.95\columnwidth]{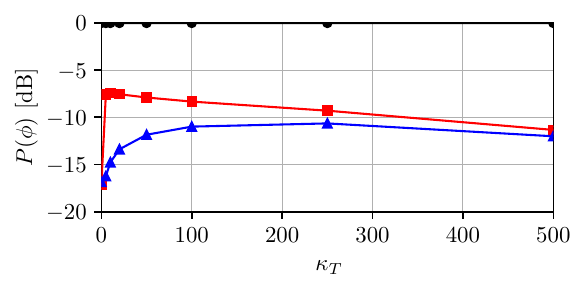}
        \label{fig:pow_vs_kappa}
		\vspace{-3mm}
    }
    \\
    \subfloat[]{
        \includegraphics[width=0.95\columnwidth]{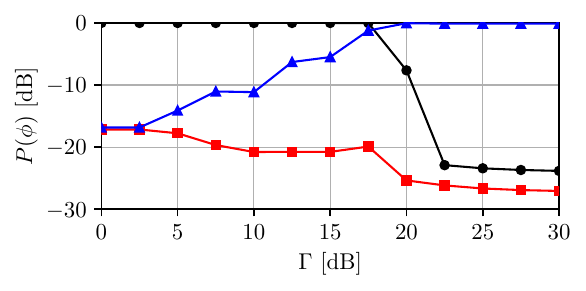}
        \label{fig:pow_vs_snr}
		\vspace{-3mm}
    }
    \caption{\Gls{tx} power for selected \gls{aod} vs a) Rician $K$-factor, b) scattering concentration $\kappa_T$ and c) user \gls{snr} constraint $\Gamma$.}
    \label{fig:pow}
\end{figure}

Finally, Fig.~\ref{fig:pow} provides a refined view of the observed trends, showing the \gls{tx} power in the sensing and communication directions, $\phi_s$, $\phi_{LoS}$, and $\mu_T$, normalized to the beampattern peak power.
It clearly reveals the gradual redistribution of power between the communication directions with $K$ and $\kappa_T$ (Fig.~\ref{fig:pow_vs_k}), as well as the shift in favor of communication for user \gls{snr} requirements above $\bar{\Gamma}_i \approx 17.5$\,dB (Fig.~\ref{fig:pow_vs_snr}), while the sensing direction otherwise retains the peak \gls{tx} power.

\section{Conclusions}
\label{sec:conclusions}
This paper considers \gls{isac} beampattern design based on the matrix nearness approach, relying only on large-scale statistics of the users' communication channels.
We investigate how channel conditions affect the optimal \gls{tx} power distribution, considering \gls{los} and \gls{nlos} channels with von Mises-distributed scattering.

The results show that the minimum user \gls{snr} requirement controls the sensing-communication tradeoff in this framework, noting that sensing is done in an opportunistic manner, while the communication objectives are enforced through feasibility constraints.
\Gls{los} propagation and concentrated scattering result in distinct communication sidelobes established in the corresponding directions, with the \gls{tx} power being divided between them according to the power ratio determined by the Rician $K$-factor.

These observations highlight the fundamental power tradeoffs underlying \gls{isac} beamforming and waveform design, which are typically hidden within tradeoff parameters of the optimization problems in the literature.
They suggest that the main propagation directions, i.e., the \gls{los} and scattering cluster directions, can be incorporated directly into the beampattern template matrix in \eqref{eq:template_mat}, where the element magnitudes can specify the desired power tradeoff between sensing and communication, as well as between different users.
This approach will be explored in future work.


\end{document}

%% file: acronyms.tex

\newacronym{aoa}{AoA}{angle-of-arrival}
\newacronym{aod}{AoD}{angle-of-departure}
\newacronym{bs}{BS}{base station}
\newacronym{csi}{CSI}{channel state information}
\newacronym{iid}{i.i.d.}{independent and identically distributed}
\newacronym{isac}{ISAC}{integrated sensing and communication}
\newacronym{los}{LoS}{line-of-sight}
\newacronym{mimo}{MIMO}{multiple-input multiple-output}
\newacronym{nlos}{NLoS}{non-LoS}
\newacronym{pdf}{PDF}{probability density function}
\newacronym{qos}{QoS}{quality-of-service}
\newacronym{rx}{Rx}{receiver}
\newacronym{snr}{SNR}{signal-to-noise ratio}
\newacronym{tx}{Tx}{transmit}
\newacronym{ula}{ULA}{uniform linear array}